\documentclass{article}

\usepackage[utf8]{inputenc}
\usepackage[T1]{fontenc}
\usepackage{hyperref}
\usepackage{url}
\usepackage{booktabs}
\usepackage{amsfonts}
\usepackage{nicefrac}
\usepackage{microtype}
\usepackage{graphicx}
\usepackage{amsmath}
\usepackage{braket}
\usepackage{float}
\graphicspath{{media/}}
\usepackage{graphicx}
\graphicspath{{Figures/}}

\usepackage{mathpazo} % Use Palatino font (looks more professional/fancy)
\usepackage[a4paper, margin=1in, top=1.2in, bottom=1.2in]{geometry} % Better margins
\usepackage{xcolor} % For link colors

\hypersetup{
    colorlinks=true,
    linkcolor=blue,
    filecolor=magenta,      
    urlcolor=blue,
    citecolor=blue,
}

\usepackage{fancyhdr}
\makeatletter
\renewcommand{\maketitle}{
  \begin{center}
    \vspace*{0.5cm}
    \hrule height 1.5pt 
    \vspace{0.6cm}
    
    {\Huge \textbf{\textsc{\@title}} \par}
    
    \vspace{0.6cm}
    \hrule height 1.5pt
    \vspace{0.8cm}
    
    {\Large \@author \par}
    \vspace{0.5cm}
  \end{center}
}
\makeatother

\title{Efficient Quantum Time Evolution of Burgers' and Navier-Stokes Equations via Tensor Networks}

\begin{document}

\maketitle

% --- AUTHOR BLOCK (FORCED SIDE-BY-SIDE) ---
    \begin{minipage}[t]{0.45\textwidth}
        \centering
        {Moshe Inger} \\
        Department of Physics \\
        Hebrew University of Jerusalem \\
        Israel \\
        \texttt{moshe.inger@mail.huji.ac.il}
    \end{minipage}
    \hfill % This pushes the two blocks apart
    \begin{minipage}[t]{0.45\textwidth}
        \centering
        {Steven Frankel} \\
        Faculty of Mechanical Engineering \\
        Technion - Israel Institute of Technology \\
        Israel \\
        \texttt{frankel@technion.ac.il}
    \end{minipage}
    
    \vspace{1cm}
    
% --- ABSTRACT (Styled to be narrower) ---
\begin{center}
    \begin{minipage}{0.9\textwidth} % Abstract width = 85% of text width
        \begin{abstract}
Simulating the nonlinear, non-unitary convection of fluid flow on quantum hardware is fundamentally hindered by exponential state preparation costs and the incompatibility of convective advection with unitary quantum mechanics. We propose an end-to-end quantum algorithmic framework for the incompressible Navier-Stokes equations that addresses these bottlenecks, and we also validate many of its components. By utilizing a Matrix Product State (MPS) architecture with sequential Singular Value Decomposition (SVD) truncation, we bound global entanglement and reduce the circuit complexity of dense fluid state preparation. The core nonlinear evolution is developed and validated on the two dimensional Burgers' equation, where spatial derivatives are discretized, block-encoded as Matrix Product Operators (MPOs), and advanced via a Trotterized Linear Combination of Unitaries (LCU). To lift this scheme to a fully coherent Navier-Stokes solver, we enforce fluid incompressibility using the Harrow-Hassidim-Lloyd (HHL) algorithm for the pressure Poisson equation, which we test numerically and validate, and execute the fractional-step update through a purely coherent LCU state-addition circuit. Stabilized by Fixed-Point Amplitude Amplification (FPAA) to prevent exponential success probability decay, our proposed framework tracks convective nonlinearities and viscous dissipation across multiple time steps. This approach could achieve significant memory compression while controlling circuit depth, establishing a pathway for computational fluid dynamics on fault-tolerant quantum architectures, which becomes scalable conditional on developing a fast-forwarding algorithm and preconditioning of the pressure solve.
        \end{abstract}
    \end{minipage}
\end{center}

\vspace{1cm} % Space between abstract and intro

% --- KEYWORDS ---
\begin{center}
\end{center}

\section{Introduction}

The numerical simulation of fluid flow, governed by the Navier-Stokes equations, remains one of the most computationally demanding challenges in modern scientific computing. Direct numerical simulation of turbulent flows is constrained by the rapid proliferation of degrees of freedom at high Reynolds numbers, prompting the exploration of quantum algorithms to exploit exponential state-space encodings \cite{siegl2026efficient, jesus2026time}. However, the fundamental incompatibility between the inherent linearity and unitarity of quantum mechanics and the non-unitary, convective nonlinearities of fluid dynamics presents a profound algorithmic bottleneck.

To bridge this gap, early frameworks predominantly relied on infinite-dimensional linear embeddings, such as Carleman linearization, to map nonlinear dynamics onto quantum linear system solvers. In practice, these methods require finite-order truncations that introduce substantial auxiliary-resource overhead and scale unfavorably with grid resolution and Reynolds numbers, often negating theoretical quantum advantages \cite{gonzalezconde2024quantum, itani2021analysis}. 

An alternative paradigm leverages Variational Quantum Algorithms (VQAs), directly encoding nonlinearities through amplitude-level products and higher-order state overlaps. Recent experimental realizations have successfully demonstrated variational time-propagation for the viscous and inviscid Burgers' equations on near-term superconducting hardware, entirely avoiding the overheads associated with linearized embeddings \cite{leong2022variational}. Despite these successes, standard state-based Hadamard product implementations typically suffer from exponentially decaying success probabilities when applied to generalized or highly turbulent fields, severely limiting their scalability. 

Recent theoretical advances have sought to circumvent these measurement limitations by integrating quantum tensor programming with classical tensor networks; by applying diagonal block encodings rather than pure state-based evaluations, hybrid tensor network frameworks have successfully decoupled success probabilities from system size, demonstrating robust scaling for turbulent regimes \cite{holscher2024quantum}. Building upon these foundations, this work presents a proof of concept of a computational fluid dynamics (CFD) solver run fully on a quantum computer, including advancement of the nonlinear velocity term, advancing from a two dimensional Burgers' equation testbed to a fully coherent solver for the incompressible Navier-Stokes equations.

\subsection{Governing Equations and Projection Method \label{subsec:equations}}
We consider the incompressible Navier-Stokes equations:
\begin{align}
\frac{\partial \mathbf{u}}{\partial t} + (\mathbf{u} \cdot \nabla)\mathbf{u} &= -\frac{1}{\rho}\nabla P + \nu \nabla^2 \mathbf{u} \\
\nabla \cdot \mathbf{u} &= 0
\end{align}

\noindent where $\textbf{u}$ is the velocity, $P$ is the pressure, $\nu$ is the kinematic viscosity ($\frac{1}{Re}$), and $\rho$ is the mass density. We employ a standard split-step projection scheme \cite{chorin68}. First, an intermediate velocity $\mathbf{u}^*$ is computed by decoupling the pressure field:
\begin{equation}
\frac{\mathbf{u}^* - \mathbf{u}^n}{\Delta t} = - (\mathbf{u}^n \cdot \nabla)\mathbf{u}^n + \nu \nabla^2 \mathbf{u}^n
\end{equation}

\noindent Taking the divergence of the pressure correction step yields the Poisson equation:
\begin{equation}
\nabla^2 P = \frac{\rho}{\Delta t} \nabla \cdot \mathbf{u}^*
\end{equation}

\noindent With $P$ determined, we project the velocity field onto the divergence-free subspace to enforce incompressibility at the next time step:
\begin{equation}
\mathbf{u}^{n+1} = \mathbf{u}^* - \frac{\Delta t}{\rho} \nabla P
\end{equation}

\begin{figure*}[t]
    \centering
    \includegraphics[width=\textwidth]{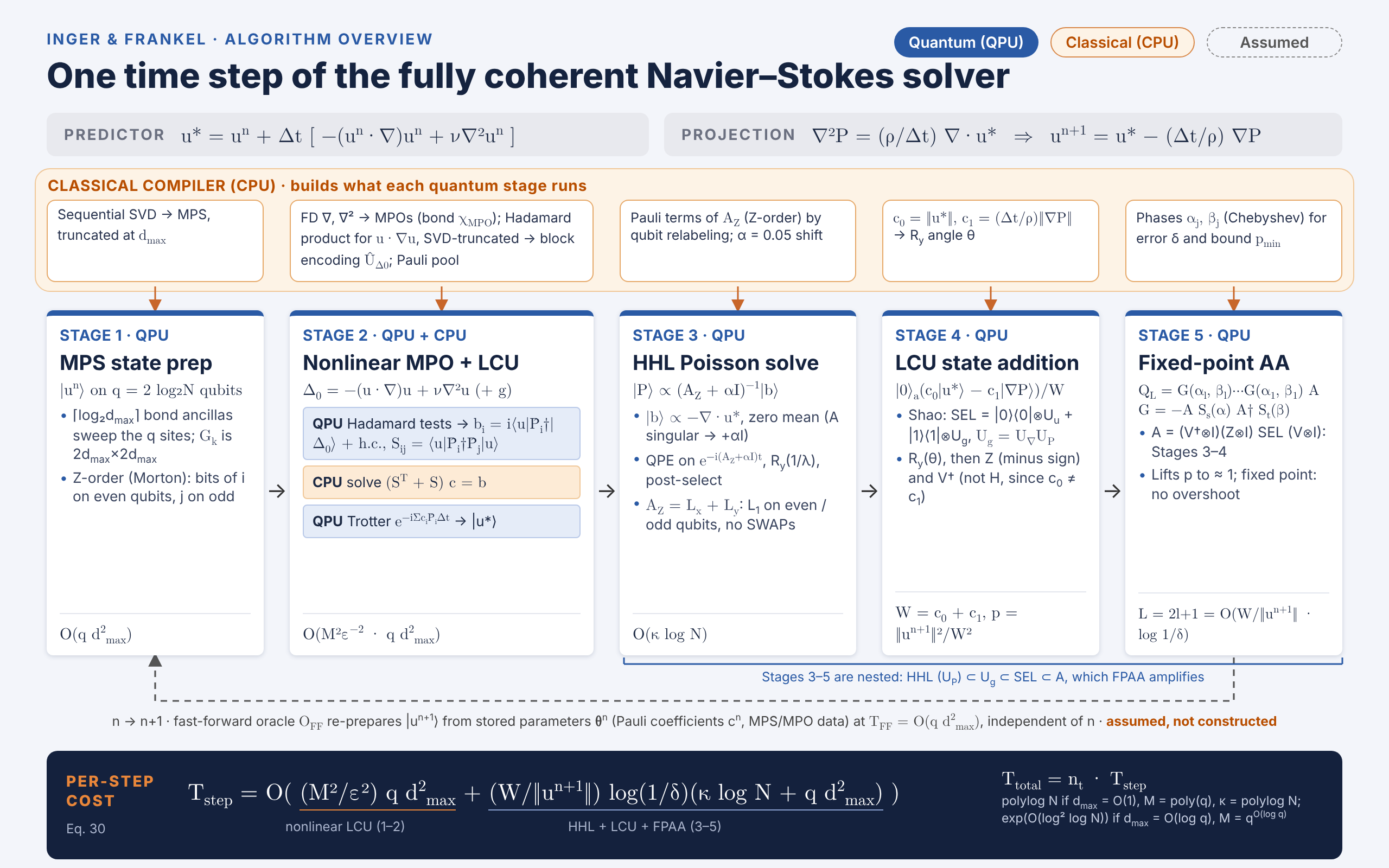}
    \caption{Overview of one time step of the fully coherent Navier--Stokes solver. A classical compiler (top row) constructs the quantities that each quantum stage executes. Stage~1 prepares the velocity state $\ket{u^n}$ on $q=2\log_2 N$ qubits as a matrix product state (MPS). Stage~2 estimates the overlaps $b_i$ and covariances $S_{ij}$ by Hadamard tests on the block-encoded MPO target $\hat U_{\Delta_0}$, the CPU solves $(S^T+S)c=b$, and a Trotterized update yields the tentative velocity $\ket{u^*}$. Stage~3 solves the pressure Poisson equation with HHL, giving $\ket{P}$. Stage~4 combines $\ket{u^*}$ and $\ket{\nabla P}$ by LCU state addition with weights $c_0=\|u^*\|$, $c_1=(\Delta t/\rho)\|\nabla P\|$, $W=c_0+c_1$; the $\ket{0}_a$ branch holds $u^{n+1}$ with probability $p=\|u^{n+1}\|^2/W^2$. Stage~5 raises this probability with fixed-point amplitude amplification (FPAA) applied to the circuit $A$ of Stages~3--4, to which the HHL solve belongs. The dashed arrow indicates the assumed fast-forward oracle that re-prepares $\ket{u^{n+1}}$ from stored parameters for the next step. The bottom bar gives the per-step cost, Eq.~\eqref{eq:Tstep}.}
    \label{fig:algorithm_overview}
\end{figure*}

First, we address the state-preparation bottleneck utilizing an MPS compilation strategy, reducing initialization complexity. The nonlinear spatial physics are subsequently propagated through an LCU built with tensor networks. Finally, we establish a pathway to fluid incompressibility and fractional-step integration on fault-tolerant hardware via the Harrow-Hassidim-Lloyd (HHL) algorithm paired with Fixed-Point Amplitude Amplification (FPAA), offering a scalable methodology for quantum CFD. We present a diagram of the end-to-end algorithm in Figure \ref{fig:algorithm_overview}.

% Preamble:
% \usepackage{graphicx}

\subsection{Numerical Discretization \label{subsec:numerical_discretization}}
The numerical framework relies on a decoupled approach for temporal and spatial discretizations. Advancement in time is treated explicitly using a first-order Forward Euler scheme \cite{anderson95}. The continuous time derivative for any given flow variable $\phi$ is approximated as:
\begin{equation}
\frac{\partial \phi}{\partial t} \approx \frac{\phi^{n+1} - \phi^n}{\Delta t} + \mathcal{O}(\Delta t)
\end{equation}
where the superscript $n$ denotes the solution evaluated at time $t = n \Delta t$, and $\Delta t$ is the uniform discrete time step size.

Spatially, we discretize the 2D domain $[0,L]^2$ onto a uniform Cartesian grid with spacing $\Delta x = \Delta y = h = L/(N+1)$. The grid nodes are indexed by $(i,j)$, with $i,j = 0,\dots,N+1$. The $N \times N$ nodes with $1 \le i,j \le N$ are the unknowns, while the nodes at $i,j \in \{0, N+1\}$ lie on the walls and carry the prescribed no-slip values (zero on all walls, except $u = U_{\mathrm{lid}}$ on the moving top wall). Spatial derivatives are approximated using second-order central differences. Combining the Forward Euler temporal discretization with these operators, the intermediate velocity field $\mathbf{u}^* = (u^*, v^*)$ is advanced as follows:
\begin{align}
u^*_{i,j} &= u_{i,j}^n + \Delta t \left[ - \left( u_{i,j}^n \frac{u_{i+1,j}^n - u_{i-1,j}^n}{2h} + v_{i,j}^n \frac{u_{i,j+1}^n - u_{i,j-1}^n}{2h} \right) + \nu \nabla^2 u_{i,j}^n \right] \\
v^*_{i,j} &= v_{i,j}^n + \Delta t \left[ - \left( u_{i,j}^n \frac{v_{i+1,j}^n - v_{i-1,j}^n}{2h} + v_{i,j}^n \frac{v_{i,j+1}^n - v_{i,j-1}^n}{2h} \right) + \nu \nabla^2 v_{i,j}^n \right]
\end{align}
where the discrete Laplacian operators $\nabla^2 u_{i,j}^n$ and $\nabla^2 v_{i,j}^n$ utilize the standard 2D 5-point finite difference stencil, and the wall values enter wherever the stencil reaches a wall node. For the scalar pressure field ($p$), the discrete two-dimensional gradient operator $\nabla p$ at node $(i,j)$ is approximated as:
\begin{equation}
\nabla P_{i,j} \approx \left( 
\frac{P_{i+1,j} - P_{i-1,j}}{2h}, \;\; 
\frac{P_{i,j+1} - P_{i,j-1}}{2h}
\right)
\end{equation}
Pressure is subject to homogeneous Neumann conditions, $\partial P/\partial n = 0$, on all walls, imposed through ghost nodes that take the value of the adjacent interior node (e.g.\ $P_{0,j} = P_{1,j}$). The discrete Laplacian applied to the pressure field is then
\begin{equation}
\nabla^2 P_{i,j} \approx \frac{P_{i+1,j} + P_{i-1,j} + P_{i,j+1} + P_{i,j-1} - 4P_{i,j}}{h^2},
\end{equation}
with the ghost-node substitution applied at the boundary nodes.

Solving this Poisson equation is the primary computational bottleneck in classical CFD. Therefore, this work aims to solve it via our quantum subroutine. To accomplish this, each discrete field is encoded in the amplitudes of a quantum state on $q = 2\log_2 N$ qubits, so that the $N^2 = 2^q$ nodal values map to the computational basis states. The nonlinear step uses a Z-order (Morton) indexing, in which the bits of the grid indices $i$ and $j$ are interleaved, with the bits of $i$ on the even qubits and those of $j$ on the odd qubits. This keeps neighboring nodes close in index and gives the derivative operators a low-bond-dimension matrix-product-operator form. The pressure Poisson equation is conveniently written in row-major order, $k = i + (j-1)N$, which is the ordering for which the 5-point stencil takes the block-tridiagonal form given below. The two orderings are related by a fixed permutation of the qubits.

We solve $A\mathbf{P} = \mathbf{b}$ with $A$ the discrete negative Laplacian, $A = -\nabla_h^2$, and $\mathbf{b} = -(\rho/\Delta t)\,\nabla_h\!\cdot\mathbf{u}^*$, so that $A$ is symmetric and positive semi-definite. In row-major order, the stencil translates into a sparse, block-tridiagonal matrix structure for $A$:
\begin{equation}
A = 
\begin{pmatrix}
D_1 & U_1 & 0 & \cdots & 0 \\
L_2 & D_2 & U_2 & \ddots & \vdots \\
0 & \ddots & \ddots & \ddots & 0 \\
\vdots & \ddots & L_{N-1} & D_{N-1} & U_{N-1} \\
0 & \cdots & 0 & L_{N} & D_{N}
\end{pmatrix}
\end{equation}

\noindent Here, each diagonal block $D_j$ is an $N \times N$ tridiagonal matrix capturing the intra-row spatial couplings along the $x$-direction:
\begin{equation}
D_j = 
\begin{pmatrix}
c_{1,j} & a & 0 & \cdots & 0 \\
a & c_{2,j} & a & \ddots & \vdots \\
0 & \ddots & \ddots & \ddots & 0 \\
\vdots & \ddots & a & c_{N-1,j} & a \\
0 & \cdots & 0 & a & c_{N,j}
\end{pmatrix}
\end{equation}

\noindent The off-diagonal blocks $L_j$ and $U_j$ are $N \times N$ diagonal matrices capturing the inter-row couplings along the $y$-direction; on a uniform grid they are constant multiples of the identity:
\begin{equation}
L_j = U_j = b\, I_N
\end{equation}

\noindent The non-zero coefficients are constant, apart from the main diagonal, which is modified at nodes adjacent to a wall by the Neumann ghost-node condition:
\begin{align}
a = b &= -\frac{1}{h^2} \quad &\text{(nearest-neighbour coupling)} \\
c_{i,j} &= \frac{4 - \delta_{i,1} - \delta_{i,N} - \delta_{j,1} - \delta_{j,N}}{h^2} \quad &\text{(main diagonal)}
\end{align}
where $\delta$ is the Kronecker delta. The diagonal is therefore $4/h^2$ in the interior, $3/h^2$ at wall-adjacent nodes, and $2/h^2$ at the corners. Because of the Neumann conditions, $A$ is singular, with the constant vector as its null space. We therefore project $\mathbf{b}$ onto zero mean, which is the compatibility condition, and solve with the regularized operator $A + \alpha I$ ($\alpha = 0.05$), which fixes the pressure up to its zero-mean part.

The state produced by the nonlinear step is indexed in Z-order, whereas $A$ above is written in row-major order. Rather than converting between the two with a network of SWAP gates, we express the Poisson operator directly in the Z-order basis. Since a qubit permutation is a similarity transformation, $A_Z = U A U^{T}$ has the same spectrum as $A$, so the phase estimation and eigenvalue inversion of the quantum linear solver are unaffected. In this basis, $A_Z$ is the sum of a one-dimensional operator acting on the even qubits and one acting on the odd qubits,
\begin{equation}
A_Z = L_x + L_y, \qquad L_x = L_1^{(0,2,\dots,n-2)} \otimes I, \quad L_y = L_1^{(1,3,\dots,n-1)} \otimes I,
\end{equation}
where $L_1$ is the one-dimensional Neumann Laplacian on $\log_2 N$ qubits, and the superscripts denote the qubits on which it acts. Its Pauli decomposition is obtained from that of $L_1$ by relabeling qubit positions, which is a classical preprocessing step that adds no gates. The velocity states from the nonlinear step can then be passed to the pressure solver without any qubit permutation, and no additional circuit depth is incurred at this interface.

\section{Quantum State Preparation via Matrix Product States}
\label{sec:prep}

A fundamental bottleneck in CFD problems on quantum computers is the exponential gate complexity typically required for dense quantum state preparation. Initializing a register of $q$ qubits into an arbitrary state naturally requires $\mathcal{O}(2^q)$ entangling gates. This introduces prohibitive circuit depths and severe decoherence. To circumvent this, we test and validate using an MPS architecture, which systematically compresses the state preparation circuit.

The fundamental advantage of the MPS architecture is its ability to reduce the complexity of quantum state initialization with respect to $q$. Using the tensor network formulation, the global state is factorized into a sequential 1D chain, requiring $q$ localized unitary operations. To determine the gate complexity of each individual operation, we consider the maximum entanglement capacity at any point in the chain. The quantum state at a given site consists of the incoming virtual bond (bounded by $d_{\text{max}}$) and the physical qubit space (dimension 2). Consequently, the classical Singular Value Decompositions (SVD) compiler outputs an isometry that is padded into a unitary matrix of maximum size $2d_{\text{max}} \times 2d_{\text{max}}$. 

Executing a unitary matrix of this dimension requires $k = \log_2(2d_{\text{max}})$ qubits. Synthesizing an arbitrary $k$-qubit unitary into native hardware CNOT gates requires $\mathcal{O}(4^k)$ operations \cite{nielsen2010quantum, shende2006synthesis}. Substituting our bound yields the hardware cost per step:
\begin{equation}
    \mathcal{O}\left(4^{\log_2(2d_{\text{max}})}\right) = \mathcal{O}\left((2d_{\text{max}})^2\right) = \mathcal{O}\left(d_{\text{max}}^2\right)
\end{equation}

To find the total circuit complexity, we multiply the $q$ sequential steps by the maximum cost per step, yielding a definitive bound of $\mathcal{O}(q \cdot d_{\text{max}}^2)$. We defer the discussion of the dependence of $d_{\text{max}}$ on $q$ to later in this paper (Section \ref{sec:scaling}). Assuming it is subexponential, which we will elucidate later, this method bypasses the exponential state preparation bottleneck.

The classical compiler processes the global fluid data by performing sequential SVD. This process factorizes the global state into a 1D chain of localized rank-3 tensors. The internal quantum entanglement of the fluid register is bounded by enforcing a maximum bond dimension, $d_{\text{max}}$. By applying a truncation threshold to the singular values at each site, we discard the weakest, highly complex microscopic correlations while preserving the dominant macroscopic features of the fluid.

To translate this compressed mathematical structure into executable quantum logic, the classical compiler pads the resulting rectangular isometries into square unitary matrices. These unitaries are then mapped to the quantum processing unit (QPU) using a sequential circuit architecture. Rather than executing an exponentially large global unitary, the compiler synthesizes a sequence of localized, low-depth gates. A set of $\log_2(d_{\text{max}})$ ancilla qubits undergoes sequential entangling operations with each successive physical qubit in the register, projecting the truncated correlation matrices into the local quantum state \cite{schon2005sequential, schon2007sequential}.

This SVD truncation directly translates to physical hardware savings. Because the bond dimension $d_{\text{max}}$ limits the size of the intermediate unitary matrices, it restricts the number of physical qubits that must interact simultaneously. Consequently, bounding the entanglement drastically reduces the required number of native two-qubit entangling gates. As demonstrated in our simulations, reducing the maximum bond dimension slashes the overall circuit depth, i.e. the number of sequential execution layers, enabling the fluid state to be prepared significantly faster.

\begin{figure}[h]
    \centering
    \includegraphics[width=1\linewidth]{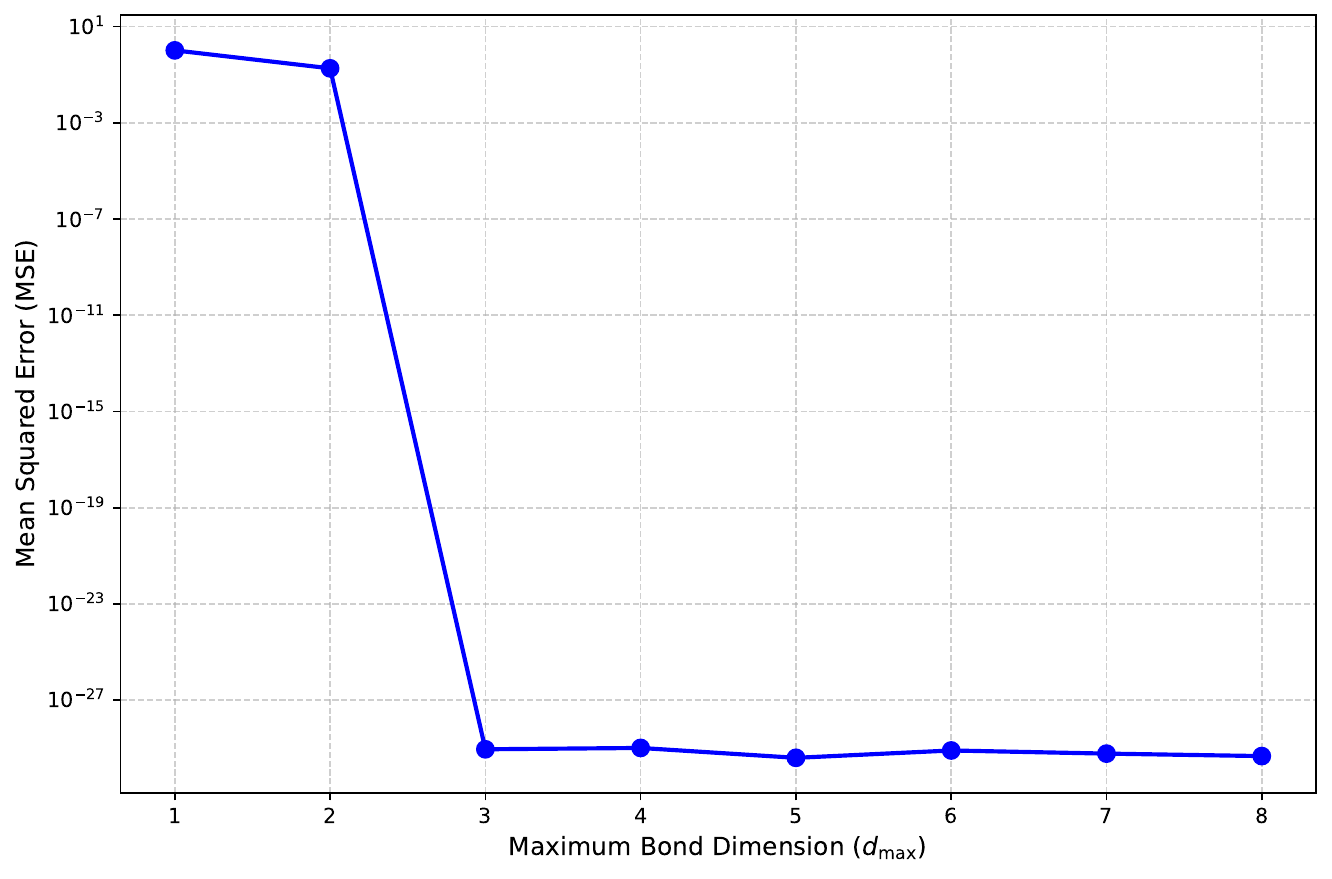}
    \caption{MSE for an 8-qubit (16x16 grid) Taylor-Green vortex state preparation as a function of the maximum bond dimension ($d_{\max}$). The plot demonstrates a dramatic drop in truncation error at a bond dimension of 3, where the MSE drops from 0.18 to approximately $9.12 \times 10^{-30}$. The corresponding hardware compilation results indicate that a maximum bond dimension of 3 requires 176 circuit layers and 87 CNOT gates. Increasing the bond dimension to 8 escalates the circuit complexity to 645 layers and 325 CNOT gates, but the error completely plateaus after a bond dimension of 3.}
    \label{fig:mps_prep}
\end{figure}

\noindent As evident in Figure \ref{fig:mps_prep}, this is a potent method for efficient preparation of many types of data sets.

\section{Hybrid Tensor Network-LCU Evolution of Burgers' Equation}
\label{sec:hybrid}

\subsection{Quantum Embedding via Tensor Networks}
\label{sec:embedding}

With a hardware-efficient state preparation primitive in hand, we test the nonlinear advancement portion of the algorithm on the two dimensional Burgers' equation. This portion is based in large part on the work of Gopalakrishnan Meena et al \cite{GopalakrishnanMeena2026TensorNetworkBurgers}. They show that the differential operators can be encoded and truncated as Matrix Product Operators (MPOs), and propose a method of advancing the nonlinear update to the fluid state on the QPU, both of which we validate and build further on in this section. 

Burgers' equation contains the same convective nonlinearity, $u\cdot\nabla u$, that appears in the momentum equation of Navier-Stokes, but without the added complexity of a coupled pressure field. It therefore serves as a less complex prototype on which we develop and validate the quantum machinery for evaluating nonlinear terms before assembling the full Navier-Stokes solver in Section~\ref{sec:coherent}.

To numerically solve the two dimensional Burgers' equation, the computational domain is first discretized spatially using a second-order central finite difference scheme. The 2D fluid velocity field, $u(x,y,t)$ and $v(x,y,t)$, discretized over $2^\frac{q}{2}$ x $2^\frac{q}{2}$ grid points, is mapped onto a register of $q$ qubits as an MPS. The corresponding classical finite-difference matrices, discrete Laplacian ($\nabla^2$) and gradient ($\nabla$) operators, are factorized via SVD and encoded as MPOs.

The physics is evaluated by applying these MPOs directly to the fluid MPS. Because spatial derivatives are inherently non-unitary, the classical compiler embeds them into an executable unitary framework via block encoding. This allows the quantum hardware to natively compute the linear diffusion term, $\nu \nabla^2 u$. The nonlinear convective term, $u \cdot \nabla u$, is evaluated by applying the block-encoded gradient MPO to the velocity MPS, followed by a Hadamard product between the original state and the gradient-modified state, denoted $u(\{x_i\}) \odot [O^\nabla u](\{x_i\})$. To prevent exponential bond dimension growth during this element-wise multiplication, SVD truncation is applied to bound the entanglement.

Having encoded the fluid state and the differential operators as MPS/MPOs, we now turn to the mechanics of advancing the state forward in time. Because the target dynamics of Burgers' equation are fundamentally non-unitary, we cannot simply apply a single evolution unitary to the fluid register; instead, the hardware measures the overlap between the current state and the desired physical update, and a classical optimizer synthesizes the best available unitary approximation to that update using an LCU of Pauli strings. The remainder of this section develops that pipeline end-to-end, from the definition of the physical target through to the extraction of the evolved fluid state.

\subsection{Formulation of the Physical Target}

The time evolution of the fluid flow is isolated to form the physical target state $\Delta_0$. For Burgers' equation, and for the time evolution of the momentum equation in the Navier-Stokes system, the ideal trajectory over a time step $\Delta t$ is defined as:
\begin{equation}
    \Delta_0 = -u\cdot\nabla u + \nu\nabla^2 u + g
\end{equation}
where $g$ represents an arbitrary forcing term. This target state $\Delta_0$ encapsulates the desired non-unitary dissipation and convection of the fluid.

\subsection{Hardware-Native Quantum Measurement}

Because the physical target state $|\Delta_0\rangle$ embodies non-unitary dissipation, it cannot be natively prepared or sustained on a QPU. Rather than attempting to explicitly construct $|\Delta_0\rangle$, the algorithm projects this idealized target onto a localized, unitary basis of anti-symmetric Pauli strings $\hat{P}_i$. The classical optimizer requires the scalar overlaps of these projections, defined as the vector $b$:
\begin{equation}
    b_i = i\langle u | \hat{P}_i^\dagger | \Delta_0 \rangle + h.c.
\end{equation}

To extract these overlaps without violating quantum unitarity, the classical compiler translates the spatial differential operators into a block encoded unitary operator, $\hat{U}_{\Delta_0}$. This technique mathematically embeds the non-unitary target physics into an executable quantum circuit.

The QPU then evaluates the projection using a Hadamard Test. An auxiliary ancilla qubit is initialized in a superposition state. The block encoded circuit $\hat{U}_{\Delta_0}$ and the Pauli string $\hat{P}_i^\dagger$ are sequentially applied to the primary fluid register as controlled operations, conditioned on the state of the ancilla. A subsequent Hadamard gate is applied to the ancilla to force quantum interference between the unperturbed fluid state and the operator-applied state. Projective measurement of this single ancilla qubit yields a probability distribution that directly correlates to the scalar overlap $b_i$.

\subsection{Circuit Compilation of Non-Unitary MPOs}

Executing the controlled MPO operations during the Hadamard Test requires translating the purely classical MPO data structures into executable quantum gates. Because the quantum hardware cannot apply an entire 1D MPO chain simultaneously, the classical computer designs a sequential circuit architecture, extremely similar to the data preparation method described in Section~\ref{sec:prep}.

The physical execution of the MPO to the fluid MPS requires a temporary expansion of the entanglement space. While the MPO is applied, the virtual bond of the fluid state (dimension at most $d_{\text{max}}$) and the virtual bond of the operator (dimension $\chi_{\text{MPO}}$) must be carried together down the register, so the sequential sweep acts on a bond space of dimension $d_{\text{max}}\,\chi_{\text{MPO}}$. The number of dedicated ancilla qubits, $q_{\text{bond}}$, required during the sweep is therefore
\begin{equation}
    q_{\text{bond}} = \lceil \log_2(d_{\text{max}} \cdot \chi_{\text{MPO}}) \rceil,
    \label{eq:qbond}
\end{equation}
where $d_{\text{max}}$ is the enforced truncation limit of the fluid state and $\chi_{\text{MPO}}$ is the bond dimension of the differential MPO after SVD truncation. The unitary applied at each site of the sweep acts on $q_{\text{bond}}+1$ qubits (the bond register and one physical qubit), so by the same synthesis argument as in Section~\ref{sec:embedding} each site costs $\mathcal{O}\big((d_{\text{max}}\,\chi_{\text{MPO}})^{2}\big)$ native gates, and a full sweep costs $\mathcal{O}\big(q\,(d_{\text{max}}\,\chi_{\text{MPO}})^{2}\big)$. The ancilla overhead of the sweep is thus logarithmic in $d_{\text{max}}\chi_{\text{MPO}}$. We discuss their dependence on $q$ below (Section \ref{sec:scaling}), but assuming it's subexponential, this circumvents the circuit depth explosion characteristic of global unitary operations.

Instead of applying a global matrix to all fluid qubits at once, the bond register is sequentially entangled with each qubit, systematically sweeping across the fluid register from one end to the other. This sweeping mechanism transfers local state information down the qubit chain.

\subsection{Classical Optimization and Time Evolution}

Once the QPU completes the Hadamard measurements, the overlap vector $b$ and the Pauli covariance matrix $S$ (where $S_{ij} = \langle u | \hat{P}_i^\dagger \hat{P}_j | u \rangle$) are returned to the classical CPU. The classical optimizer minimizes the difference between the ideal non-unitary target and the available unitary operations by solving the linear system $(S^T + S)c = b$. 

The resulting coefficient vector $c$ defines the optimal Hermitian generator $\hat{A} = \sum c_i \hat{P}_i$. The quantum state is finally evolved forward in time via Trotterized execution:
\begin{equation}
    e^{-i\hat{A}\Delta t}|u\rangle = e^{-i(\sum_i c_i \hat{P}_i)\Delta t}|u\rangle
\end{equation}
This physical execution of sequential Pauli rotations represents the unitary evolution of the system, advancing the fluid state by $\Delta t$ while adhering to the physical constraints of the hardware.

% Preamble: \usepackage{graphicx}

\begin{figure}[htbp]
    \centering
    \includegraphics[width=0.8\linewidth]{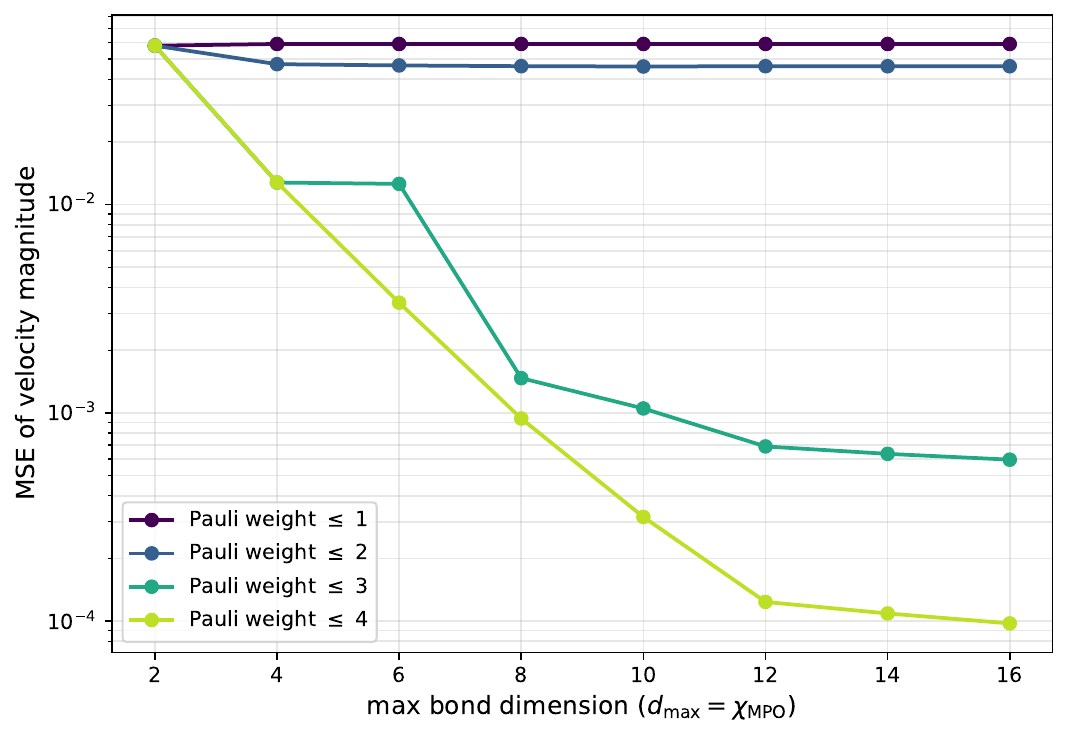}
    \caption{MSE of the velocity magnitude after 100 time steps ($\Delta t = 0.005$, $\nu = 0.01$) for the 2D Burgers' equation on a $32\times32$ grid (8 qubits), evolved with the hybrid MPS/MPO-LCU scheme, versus the maximum bond dimension ($d_{\max} = \chi_{\mathrm{MPO}}$), with one curve per Pauli-string pool (maximum weight $\leq 1$ to $\leq 4$). The initial condition is a diagonal sine wave, $u = v = \sin(x+y)/\sqrt{2}$, and the error is measured against a classical forward-Euler reference at the same resolution.}
    \label{fig:burgers_mse_bond}
\end{figure}

% Requires: \usepackage{graphicx}, \usepackage{amsmath}, \usepackage{amssymb}
\begin{figure}[htbp]
  \centering
    \includegraphics[width=\columnwidth]{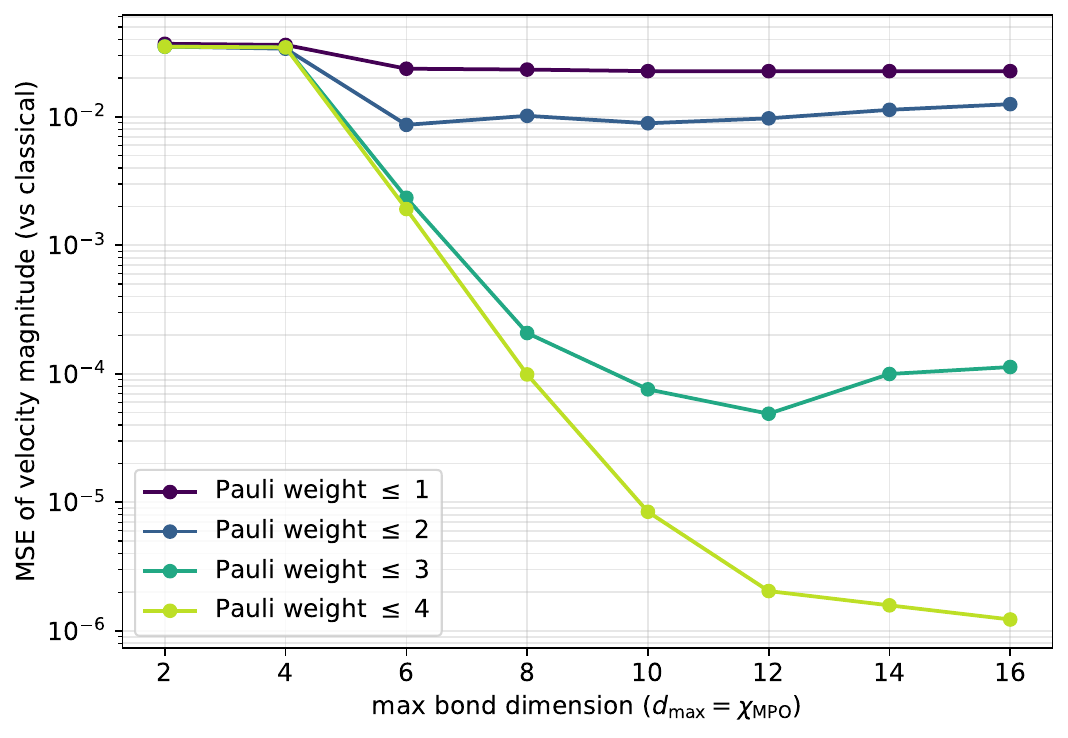}
  \caption{%
    Convergence of the hybrid LCU/classical solver for the two-dimensional
    lid-driven cavity ($\mathrm{Re}=100$) as a function of tensor-network
    truncation and ansatz locality. The MSE of the
    velocity magnitude $|\mathbf{u}|=\sqrt{u^{2}+v^{2}}$ is evaluated at
    $t=1$ (1000 steps, $\Delta t=10^{-3}$) on a $128\times128$ interior grid
    ($n=14$ qubits, Z-curve ordering) against a classical reference solution
    computed on the same grid with identical time step and projection scheme,
    but with an exact (untruncated) explicit-Euler Burgers update. The
    abscissa is the maximum bond dimension, with the MPS state,
    MPO$\cdot$MPS and Hadamard-product truncations and the MPO operators all
    constrained to a common value $d_{\max}=\chi_{\mathrm{MPO}}$. Each curve
    corresponds to an LCU operator pool restricted to Pauli strings of weight
    $\leq 1$ (purple), $\leq 2$ (blue), $\leq 3$ (teal) and $\leq 4$
    (yellow-green). The nonlinear sub-step is advanced
    via the LCU quantum subroutine with Trotterised Pauli rotations,
    while the pressure Poisson solve and the projection are performed
    classically. For $d_{\max}\le 4$ all pools saturate at
    $\mathrm{MSE}\approx3$--$4\times10^{-2}$, indicating that the bond
    dimension lies below the exact MPO ranks of the finite-difference
    operators (3 for the first derivatives, 5 for the Laplacian), so that the
    discretised operators themselves are distorted. Beyond this threshold the
    error is limited by the expressivity of the ansatz: the weight-1 and
    weight-2 pools plateau at $\sim2\times10^{-2}$ and $\sim10^{-2}$,
    respectively, whereas the weight-3 and weight-4 pools decrease by roughly
    two and four orders of magnitude. The weight-4 pool decreases
    monotonically to $\approx1.2\times10^{-6}$ at $d_{\max}=16$, while the
    weight-3 pool attains a minimum near $d_{\max}=12$ and rises slightly
    thereafter, suggesting that its error is dominated by the pool-restricted approximation rather than by MPS truncation. The vertical axis is
    logarithmic.%
  }
  \label{fig:ldc_mse_vs_bond}
\end{figure}

The update is applied once per time step, so the state at step $n$ is formally
$|u^{n}\rangle=\prod_{k=1}^{n}e^{-i\hat A_k\Delta t}|u^{0}\rangle$, and preparing it by naively replaying all previous steps would cost a depth growing linearly in $n$ (and quadratically in the total cost of a simulation). We therefore assume access to a fast-forwarding oracle $\mathcal{O}_{\mathrm{FF}}$ that, given the parameters stored from the previous step, $\boldsymbol{\theta}^{n-1}$ (the Pauli coefficients $\mathbf{c}^{n-1}$ together with the MPS/MPO data of the compiled circuit), prepares $|u^{n}\rangle$ with a gate cost $T_{\mathrm{FF}}$ that is independent of $n$ and of the full history of the pool of previous states. There are a number of proposed methods to accomplish this, such as variational methods \cite{Cirstoiu2020VFF} or MPS enhanced tomography methods \cite{Cramer2010MPSTomography}. In the complexity analysis below we take $T_{\mathrm{FF}}=\mathcal{O}(q\,d_{\max}^{2})$, i.e.\ equal to the cost of a single MPS preparation. We stress that this is an assumption of the present work and not a construction: the existence and creation of such an oracle for the nonlinear dynamics considered here is left to future work.

\noindent That being said, Figure \ref{fig:burgers_mse_bond} displays that this algorithm is fairly accurate when applied to the 2D Burgers' equation, even for a small pool size relative to the number of grid points. 

\subsection{Scaling of $d_{max}$}
\label{sec:scaling}
The cost of every quantum primitive developed in this section is controlled by the truncation bound $d_{\max}$. State preparation costs $\mathcal{O}(q\,d_{\max}^{2})$. Each Hadamard test therefore has depth $\mathcal{O}(q\,d_{\max}^{2})$. A single LCU step requires $M$ overlaps $b_i$ and $\mathcal{O}(M^{2})$ covariance entries $S_{ij}$, where $M$ is the size of the Pauli pool, so the per-step cost of the nonlinear sub-step is $\mathcal{O}(M^{2}\,q\,d_{\max}^{2})$ up to shot-noise factors. We defer a full proof of the theoretical bound of $d_{max}$ with respect to $q$ for future work. Based on our simulation data, we assume that the two following regimes, both of which afford an advantage, are reasonable extrapolations. If a constant $d_{\max}$ suffices independently of $q$, as suggested by the plateau in Fig.~\ref{fig:burgers_mse_bond}, then the circuit depth grows only as $\mathcal{O}(q)=\mathcal{O}(\log N)$ and, for a pool of bounded Pauli weight, $M=\mathrm{poly}(q)$. The nonlinear evolution step then costs $\mathrm{polylog}(N)$, an exponential reduction relative to the $\mathrm{poly}(N)$ cost of classical grid-based methods, in the same sense as the speedup of HHL. If instead $d_{\max}$ must grow logarithmically with $q$, resolving the correlations retained at this bond dimension requires Pauli strings of weight $w=\mathcal{O}(\log q)$, so the pool grows as $M=\mathcal{O}(q^{\,w})=q^{\mathcal{O}(\log q)}=\exp\!\big(\mathcal{O}(\log^{2} q)\big)$. The cost is then $\exp\!\big(\mathcal{O}(\log^{2}\log N)\big)$, which is quasi-polynomial in $\log N$ and still super-polynomially smaller than the $\mathrm{poly}(N)=2^{q}$ classical cost. This is a quasi-exponential speedup, with a logarithm in the exponent of the pool size. Only if $d_{\max}$ grows polynomially in $q$ does the advantage vanish.

\section{Toward a Fully Coherent Navier-Stokes Solver}
\label{sec:coherent}

The Burgers' equation testbed of Section~\ref{sec:hybrid} validates that an LCU-Pauli decomposition strategy can faithfully track non-unitary, nonlinear fluid dynamics using only unitary quantum operations. Two ingredients are still required to lift this scheme to the full incompressible Navier-Stokes equations. First, incompressibility must be enforced at every time step by projecting the tentative velocity field onto a divergence-free manifold, which requires solving the pressure Poisson equation. Second, the fractional-step update itself requires subtracting one quantum-encoded array from another, an operation forbidden in its native form by the no-cloning theorem. We resolve the first requirement with the HHL quantum linear systems algorithm, and the second with an LCU-based quantum state addition circuit stabilized by FPAA, so that the entire fractional-step update $u^{n+1} = u^* - \frac{\Delta t}{\rho}\nabla P$ can, in principle, be executed coherently on a Fault-Tolerant Quantum Computer (FTQC).

\subsection{Quantum Pressure Poisson Solve via HHL}
\label{sec:hhl}

Once the intermediate velocity field $u^*$ has been advanced through the nonlinear convection and viscous diffusion sub-step of Section~\ref{sec:hybrid}, incompressibility is enforced by solving the pressure Poisson equation, $\nabla^2 P = \frac{\rho}{\Delta t}\nabla \cdot u^*$. Rather than performing this linear solve classically, we delegate it to the HHL algorithm \cite{harrow2009quantum}, executed natively on the QPU.

The HHL routine begins by loading the divergence source term $\nabla \cdot u^*$ into a quantum register as the state $\ket{b}$. The discrete Laplacian is then simulated as a Hamiltonian via Trotterized evolution, $e^{-i\nabla^2 t}$, and Quantum Phase Estimation is used to encode its eigenvalues onto an ancillary register. A controlled rotation conditioned on the estimated eigenvalues inverts each eigencomponent, and uncomputation of the phase estimation register yields, upon post-selection on the ancilla, the state $\ket{P} \propto (\nabla^2)^{-1}\ket{b}$: the pressure field, encoded as the amplitude distribution of a $q=2\log_2 N$-qubit register for a 2D $N$ x $N$ grid. We denote the composite unitary implementing this pipeline $U_P$.

Because the runtime of the phase estimation subroutine is set by the spectral gap of $\nabla^2$, the depth and fidelity of this pressure solve are governed by the condition number $\kappa$ of the discretized Laplacian, the same quantity that controls the resource estimates of Section~\ref{sec:resources}.

\begin{figure}[thbp]
    \centering
    \includegraphics[width=0.85\columnwidth]{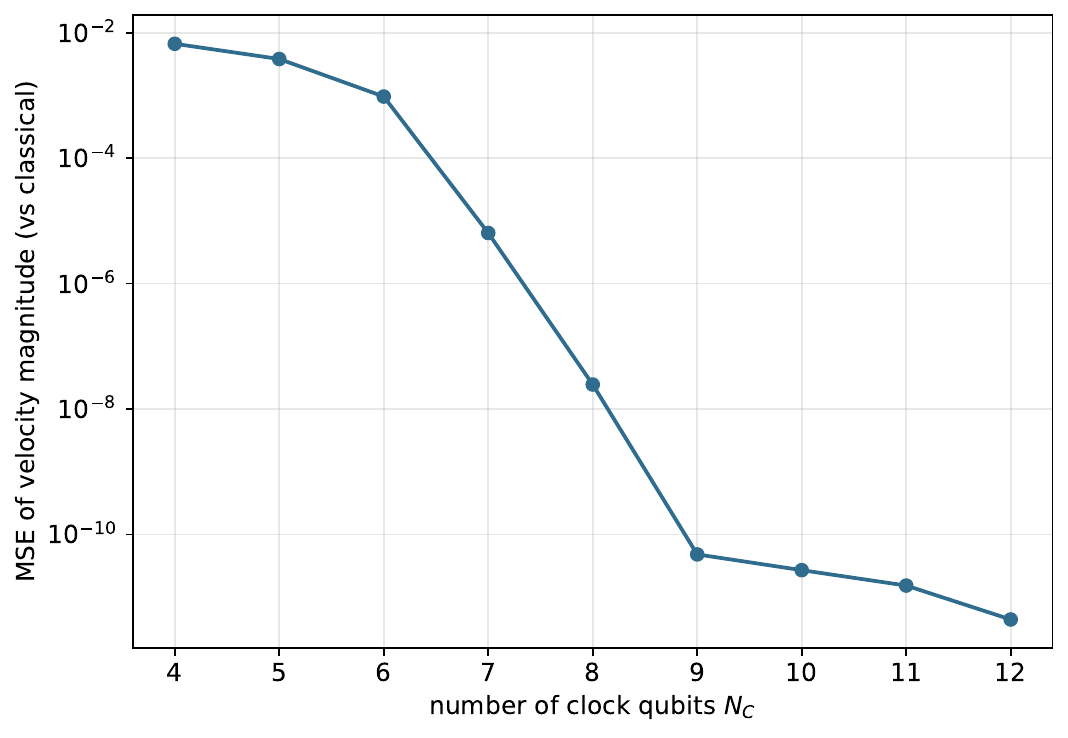}
    \caption{%
        Convergence of the HHL-based pressure solve with the number of clock qubits $N_C$ for the
        two-dimensional lid-driven cavity at $\mathrm{Re}=100$.
        The vertical axis is the mean squared error (MSE) of the velocity magnitude
        $\lvert\mathbf{u}\rvert=\sqrt{u^{2}+v^{2}}$ at the final time $t=1$ ($1000$ steps of
        $\Delta t=10^{-3}$), relative to a fully classical solver on the same $16\times16$ grid ($8$ problem qubits)
        with identical time step and projection scheme.
        The advection-diffusion sub-step and the projection are classical in both runs, so the MSE isolates the error
        introduced by the emulated HHL pressure solve. The emulation includes the finite clock register,
        the eigenvalue-inversion rotation as built by the exact-reciprocal gate, Lie-Trotter error in the
        phase-estimation unitaries, post-selection, and an amplitude-estimation error model with relative error $10^{-4}$.
        The error decreases monotonically with $N_C$: from $\sim6\times10^{-3}$ at $N_C=4$ to
        $\sim10^{-3}$ at $N_C=6$, then by roughly eight further orders of magnitude to $\sim5\times10^{-11}$ at $N_C=9$.
        This is consistent with the smooth, low-wavenumber pressure modes (small eigenvalues of the Neumann Laplacian)
        becoming resolved by the clock register as $N_C$ grows, which reduces the clipping and spectral leakage
        of the eigenvalue inversion.
        For $N_C\geq9$ the curve flattens and decreases only slowly, reaching $\sim4\times10^{-12}$ at $N_C=12$,
        indicating that the remaining error is dominated by contributions independent of the clock resolution,
        such as the diagonal regularization of the singular Neumann operator, Lie--Trotter error and the amplitude-estimation error model.%
    }
    \label{fig:ldc_mse_vs_clock}
\end{figure}

\begin{figure}[tbhp]
    \centering
    \includegraphics[width=\columnwidth]{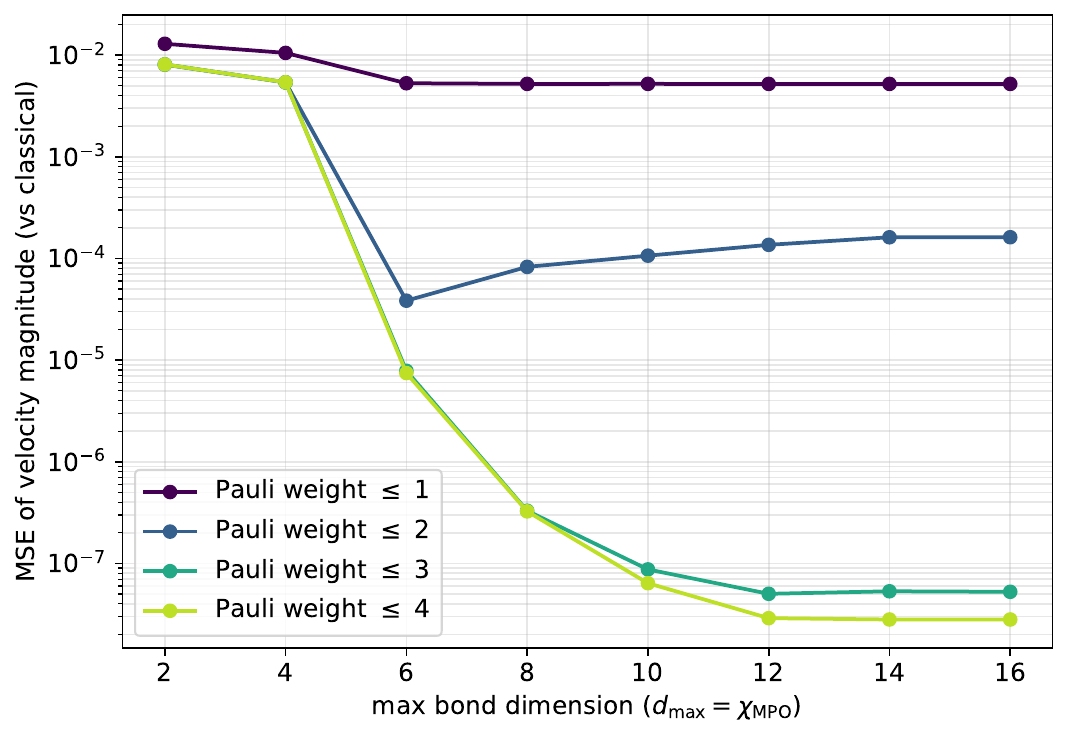}
    \caption{%
    Accuracy of the hybrid LCU-HHL solver for the two-dimensional lid-driven cavity flow
    ($\mathrm{Re}=100$, $16\times16$ interior nodes encoded on $8$ qubits in Z-curve ordering)
    as a function of the maximum bond dimension $d_{\max}=\chi_{\mathrm{MPO}}$ of the
    MPS/MPO pipeline, for Pauli pools restricted to strings of weight at most $w=1,2,3,4$.
    The ordinate is the mean-squared error (MSE) of the velocity magnitude
    $|\mathbf{u}|=\sqrt{u^{2}+v^{2}}$ with respect to a classical reference solution computed on the same grid with
    the same time step, fractional-step scheme, exact Burgers update, and exact discrete-cosine-transform Poisson solve,
    evaluated at the final time $t=1$ ($1000$ steps of $\Delta t=10^{-3}$).
    In each step, the nonlinear advection--diffusion sub-step is advanced by an LCU pool with Trotterised Pauli rotations, using a target vector built from SVD-truncated
    MPS/MPO operations, and the state is re-compressed to an MPS after each update.
    The pressure Poisson equation is solved by an emulated HHL algorithm with $N_C=10$ clock qubits, a
    Lie--Trotter Hamiltonian simulation of the Neumann Laplacian, post-selection, and a
    relative amplitude-estimation error of $10^{-4}$; the velocity is then corrected by a classical projection.
    Weight-1 pools saturate at $\mathrm{MSE}\approx5\times10^{-3}$ for $d_{\max}=6$, and weight-2 pools reach a
    minimum of $\approx4\times10^{-5}$ at $d_{\max}=6$ before rising to a plateau near $1.6\times10^{-4}$.
    Pools with $w\geq3$ are nearly indistinguishable for $d_{\max}\leq8$ and decrease by roughly five orders of magnitude between $d_{\max}=4$ and $d_{\max}=12$, saturating at $\approx5\times10^{-8}$ ($w=3$) and $\approx3\times10^{-8}$ ($w=4$), which indicates that the remaining error is set by factors other than the bond dimension, such as the expressivity of the Pauli pool, Trotter error, and the finite-precision HHL stage.}
    \label{fig:ldc_vqte_hhl_mse_bond}
\end{figure}

In order to push both the LCU determination of $u^\star$ and the HHL pressure solver to higher parameters, i.e, grid points and clock qubits, we first test both separately, performing the remaining steps of the solution with conventional classical methods. Figure \ref{fig:ldc_mse_vs_bond} shows the accuracy of the LCU algorithm, placed in an otherwise classical Navier Stokes solver, with a small pool of Pauli strings and a small $d_{max}$ even at a large grid size, in this case 128 x 128. Figure \ref{fig:ldc_mse_vs_clock} displays the converging accuracy of HHL to solve the pressure Poisson equation, in an otherwise classical Navier Stokes solver, as the number of clock qubits increases. Finally, for a set number of clock qubits, Figure \ref{fig:ldc_vqte_hhl_mse_bond} displays the accuracy of both the LCU algorithm finding $u^\star$ as well as HHL solving for the pressure as a function of both the bond dimension of the MPS and MPO pipeline and as a function of the number of Pauli strings used. Even for a maximum weight as small as 3, the error monotonically decreases with a higher bond dimension to orders of magnitude less than one percent.  

\subsection{LCU State Addition with Fixed-Point Amplitude Amplification}
\label{sec:lcu}

With the pressure field $\ket{P}$ prepared by the HHL circuit of Section~\ref{sec:hhl}, the remaining operation in the fractional-step scheme is the update $u^{n+1} = u^* - \frac{\Delta t}{\rho}\nabla P$. On a quantum register this is a sum of two states, which is not a unitary map and therefore cannot be applied deterministically. We implement it coherently, without leaving the quantum processor, as an LCU followed by postselection on an ancilla, following the construction of Shao~\cite{shao2018linear} for linear combinations of quantum states with arbitrary coefficients. The postselection probability is then raised by FPAA~\cite{yoder2014fixed}.

Let $U_u$ denote the unitary preparing the tentative velocity state, $U_u\ket{0}_s = \ket{u^*}$, and let $U_P$ denote the HHL-based Poisson solver, $U_P\ket{0}_s = \ket{P}$. Let $U_\nabla$ be the block-encoded gradient operator satisfying $U_\nabla\ket{P} = \ket{\nabla P}$, and define $U_g \equiv U_\nabla U_P$. All states are normalized, so the physical magnitudes of the two fields must be carried by the LCU coefficients. We therefore define
\begin{equation}
    c_0 = \lVert u^* \rVert, \qquad c_1 = \frac{\Delta t}{\rho}\,\lVert \nabla P \rVert, \qquad W = c_0 + c_1,
    \label{eq:lcu-coeffs}
\end{equation}
so that the target vector is $u^{n+1} = c_0\ket{u^*} - c_1\ket{\nabla P}$. The norm $\lVert u^*\rVert$ is available from the normalization of the preceding stage, and $\lVert\nabla P\rVert$ follows from the HHL scale factor and the normalization of the gradient operator.

The circuit uses a single ancilla qubit $a$ and the $N$-qubit system register $s$, both initialized in $\ket{0}$. A single-qubit rotation $V = R_y(\theta)$ with $\theta = 2\arctan\sqrt{c_1/c_0}$ prepares the ancilla in
\begin{equation}
    V\ket{0}_a = \frac{1}{\sqrt{W}}\left(\sqrt{c_0}\ket{0}_a + \sqrt{c_1}\ket{1}_a\right),
\end{equation}
so that the squared amplitudes of the two branches are proportional to the desired weights. The ancilla then controls the generation of the two fluid states in the system register through the select operation
\begin{equation}
    \mathrm{SEL} = \ket{0}\!\bra{0}_a \otimes U_u + \ket{1}\!\bra{1}_a \otimes U_g .
\end{equation}
A Pauli-$Z$ gate on the ancilla follows, introducing a relative phase of $-1$ on the $\ket{1}_a$ branch. This phase implements the subtraction in the update rule; it cannot originate from the $R_y$ rotation, which produces only positive real amplitudes. The resulting entangled state is
\begin{equation}
    \ket{\psi_{\text{ent}}} = \frac{1}{\sqrt{W}}\left(\sqrt{c_0}\,\ket{0}_a\ket{u^*}_s - \sqrt{c_1}\,\ket{1}_a\ket{\nabla P}_s\right).
\end{equation}

The two branches are combined by interference on the ancilla. Because $c_0 \neq c_1$ in general, a Hadamard gate would produce equal weights and hence the wrong linear combination. We instead apply $V^\dagger$, for which $\bra{0}V^\dagger = W^{-1/2}\left(\sqrt{c_0}\bra{0} + \sqrt{c_1}\bra{1}\right)$, yielding
\begin{equation}
    \ket{\psi_{\text{final}}} = \ket{0}_a \otimes \frac{c_0\ket{u^*} - c_1\ket{\nabla P}}{W} + \ket{1}_a \otimes \ket{\phi_{\perp}},
\end{equation}
where $\ket{\phi_{\perp}}$ is an unnormalized state in the $\ket{1}_a$ subspace. The $\ket{0}_a$ branch is the unnormalized updated velocity $u^{n+1}/W$. Defining the full circuit $A = (V^\dagger \otimes I)(Z\otimes I)\,\mathrm{SEL}\,(V\otimes I)$, we have $\ket{\Psi_{\text{final}}} = A\ket{0}_a\ket{0}_s$. Any flag qubits of the block-encoded gradient are included in the success condition, and their subnormalization $\alpha_\nabla$ is absorbed by replacing $c_1$ with $\alpha_\nabla c_1$, which reduces the success probability accordingly.

The probability of finding the ancilla in $\ket{0}_a$ is
\begin{equation}
    p = \frac{\lVert c_0\ket{u^*} - c_1\ket{\nabla P}\rVert^2}{W^2} = \frac{\lVert u^{n+1}\rVert^2}{\left(\lVert u^*\rVert + \frac{\Delta t}{\rho}\lVert\nabla P\rVert\right)^2}.
\end{equation}
Since the projection step removes the gradient component of $u^*$, $\lVert u^{n+1}\rVert \le \lVert u^*\rVert$ and hence $p \le (c_0/W)^2 < 1$, with $p$ largest when $\ket{u^*}$ and $\ket{\nabla P}$ are close to antiparallel. Direct postselection would therefore succeed only with probability $p$ at every time step. After a successful measurement the physical norm is recovered as $\lVert u^{n+1}\rVert = W\sqrt{p}$, so that the state can be rescaled consistently in the next step.

\begin{figure*}[t]
  \centering
  \includegraphics[width=\textwidth]{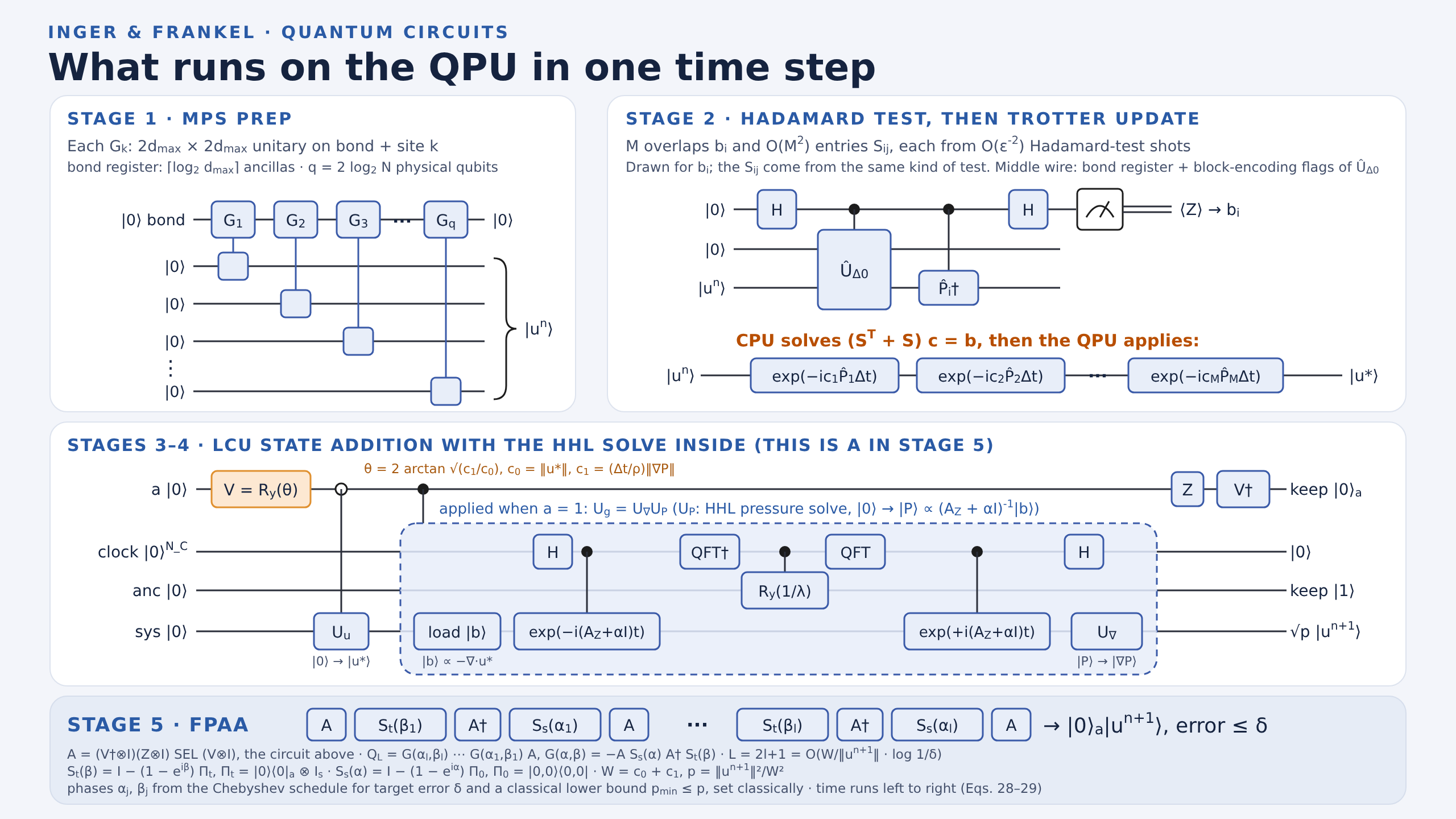}
  \caption{Quantum circuits executed on the QPU in one time step of the fully coherent Navier--Stokes solver. Stage~1 is the MPS state preparation, in which a bond register of $\lceil\log_2 d_{\max}\rceil$ ancilla qubits is sequentially entangled with each of the $q=2\log_2 N$ physical qubits (Z-order) through unitaries $G_k$ of size $2d_{\max}\times 2d_{\max}$. Stage~2 is the Hadamard test for the overlaps $b_i$ (the $S_{ij}$ are estimated by the same kind of test), using the block-encoded target $\hat U_{\Delta_0}$, whose middle wire holds the bond register and block-encoding flags, and the Pauli string $\hat P_i^\dagger$; after the classical solve of $(S^T+S)c=b$, the Trotterized update $e^{-i\hat A\Delta t}$ yields $\ket{u^*}$. Stages~3--4 are the LCU state addition: the ancilla $a$ is rotated by $V=R_y(\theta)$, $\theta=2\arctan\sqrt{c_1/c_0}$; the select operation applies $U_u$ ($\ket{0}\to\ket{u^*}$) when $a=0$ and $U_g=U_\nabla U_P$ when $a=1$; $Z$ and $V^\dagger$ close the circuit. $U_P$ is the HHL pressure solve (load $\ket{b}$, clock register of $N_C$ qubits, QPE with $e^{\mp i(A_Z+\alpha I)t}$, controlled $R_y(1/\lambda)$, inverse QPE), and $U_\nabla$ is the block-encoded gradient (its flag qubits join the success condition and its subnormalization rescales $c_1$). Postselecting on $\ket{0}_a$ leaves $\sqrt{p}\,\ket{u^{n+1}}$ on the system register. Stage~5 is FPAA, $Q_L=G(\alpha_l,\beta_l)\cdots G(\alpha_1,\beta_1)A$ with $G(\alpha,\beta)=-A\,S_s(\alpha)A^\dagger S_t(\beta)$, where $A=(V^\dagger\otimes I)(Z\otimes I)\,\mathrm{SEL}\,(V\otimes I)$ is the full circuit of Stages~3--4 and $L=2l+1$. Time runs from left to right.}
 \label{fig:qpu_circuits}
\end{figure*}

To raise this probability we apply amplitude amplification. Standard Grover-type amplification rotates the state by a fixed angle per iteration, so that the required number of iterations depends on the unknown value of $p$ and the state overshoots the target if too many are used. FPAA removes this sensitivity: given only a lower bound $p_{\min} \le p$, it prepares a state whose failure probability is at most $\delta^2$, and the error decreases monotonically with the number of iterations. The method replaces the fixed $\pi$ phase inversions by a sequence of phases $\{\alpha_j,\beta_j\}_{j=1}^{l}$, with $L = 2l+1$ applications of $A$ or $A^\dagger$. Writing $\Pi_t = \ket{0}\!\bra{0}_a \otimes I_s$ for the projector onto the target subspace and $\Pi_0 = \ket{0,0}\!\bra{0,0}$ for the projector onto the initial state, we define the phase-parameterized reflections
\begin{equation}
    S_t(\beta) = I - (1 - e^{i\beta})\,\Pi_t, \qquad S_s(\alpha) = I - (1 - e^{i\alpha})\,\Pi_0,
\end{equation}
and the generalized iterate $G(\alpha,\beta) = -A\,S_s(\alpha)\,A^\dagger\,S_t(\beta)$. The amplified circuit is
\begin{equation}
    \mathcal{Q}_L = \left[\prod_{j=1}^{l} G(\alpha_j,\beta_j)\right] A,
\end{equation}
with phases determined by the Chebyshev-based schedule of Yoder \emph{et al.}~\cite{yoder2014fixed} for the chosen $\delta$ and $p_{\min}$. The required number of iterations scales as $\mathcal{O}\!\left(\log(1/\delta)/\sqrt{p_{\min}}\right)$, which retains the quadratic advantage over repeated postselection. Because the amplification is unitary and its error is bounded independently of the exact $p$, the update step can be embedded in the time-marching loop at a predictable circuit depth, with $p_{\min}$ supplied by a classical estimate of the ratio $\lVert u^{n+1}\rVert/W$. We provide a circuit diagram summarizing all of this in Figure \ref{fig:qpu_circuits}.

% Preamble: \usepackage{graphicx}
% Optional: \usepackage{amsmath}, \usepackage{siunitx}

%\begin{figure}[t]
%    \centering
    %\includegraphics[width=0.8\linewidth]{LDC_MSE_vs_bond_Q10_Wsweep1-2-3-4_S200.pdf}
   % \caption{Accuracy of the hybrid VQTE--classical solver for the lid-driven cavity ($Re=100$, $32\times32$ interior nodes encoded on $n=10$ qubits, $200$ time steps of $\Delta t=0.005$). The mean squared error (MSE) of the velocity magnitude at $t_\mathrm{final}$, measured against the fully classical solver on the same grid with the same time step and projection scheme, is plotted against the maximum bond dimension ($d_{\max}=\chi_{\mathrm{MPO}}$) of the MPS/MPO/SVD-truncation pipeline. Each curve corresponds to a different maximum Pauli weight of the VQTE operator pool.}
    %\label{fig:ldc_mse_vs_bond}
%\end{figure}

\subsection{Fault-Tolerant Resource Estimates}
\label{sec:resources}

While the fully coherent approach achieves exponential memory compression, requiring only $\mathcal{O}(\log N)$ qubits for the fluid system register, it incurs a severe circuit depth penalty. 

Let $\kappa$ denote the condition number of the discrete Laplacian matrix, which, as discussed in Section~\ref{sec:hhl}, also governs the depth of the HHL pressure solve. The depth required to prepare the initial state is dominated by the Hamiltonian simulation subroutine, scaling as $\mathcal{O}(\kappa \log N)$. Because each of the $L$ FPAA iterations requires executing the entire preparation circuit both forward and backward, the circuit depth scales linearly with $L$. 

For the unpreconditioned five-point Neumann Laplacian on a uniform grid,
the largest eigenvalue is $\lambda_{\max}\approx 8/h^{2}$, while the smallest
eigenvalue on the zero-mean subspace is $\mathcal{O}(1)$ (it is set by the
lowest nonzero mode, of order $\pi^{2}/L^{2}$, and the regularization
$\alpha$ bounds the spectrum from below). Hence
$\kappa=\Theta(N^{2})$ in the grid size $N$, and the HHL contribution to
Eq.~\eqref{eq:Tstep} scales polynomially in $N$ for the construction
presented here. The $\mathrm{polylog}(N)$ per-step cost stated below
therefore holds only conditionally on a preconditioner that reduces the
effective condition number to $\kappa_{\mathrm{eff}}=\mathrm{polylog}(N)$.
The integration of such a preconditioner into the quantum pressure solve
(for example, a multigrid-type or MPO-based approximate inverse of the
Laplacian) is left to future work.

The depth of a single fully-coherent fractional step has three contributions. (i) The HHL pressure solve costs $\mathcal{O}(\kappa\log N)$ per application. (ii) Preparing $|u^{*}\rangle$ costs $T_{\mathrm{FF}}$, which under the fast-forwarding assumption is $\mathcal{O}(q\,d_{\max}^{2})$ and independent of the time-step index $n$. (iii) The LCU/FPAA circuit executes both of these forward and backward $L$ times, so its depth scales linearly with $L$. To bound the target error to a threshold $\delta$, the required sequence length scales as
$L=\mathcal{O}\!\left(\frac{W}{\|u^{n+1}\|}\log(1/\delta)\right)$,
where $W=c_0+\alpha_\nabla c_1=\|u^*\|+\alpha_\nabla\frac{\Delta t}{\rho}\|\nabla P\|$
is the LCU normalization of Eq.~\eqref{eq:lcu-coeffs}, with $\alpha_\nabla$ the subnormalization
of the block-encoded gradient (Sec.~\ref{sec:lcu}). The nonlinear sub-step additionally requires $M$ overlaps and $\mathcal{O}(M^{2})$ covariance entries, each estimated from $\mathcal{O}(\varepsilon^{-2})$ Hadamard test shots of depth $\mathcal{O}(q\,d_{\max}^{2})$. The cost of a single fractional step is therefore
\begin{equation}
  T_{\rm step}=\mathcal{O}\Big(
  \underbrace{\frac{M^2}{\epsilon^2}\,q\,d_{\max}^2}_{\text{Non-Linear LCU}}
  + \underbrace{\frac{W}{\|u^{n+1}\|}\log(1/\delta)\,\big(\kappa\log N+q\,d_{\max}^2\big)}_{\text{HHL + LCU + FPAA}}
\Big),
  \label{eq:Tstep}
\end{equation}
and the total cost of a simulation with $n_t$ time steps is $T_{\mathrm{total}}=n_t\,T_{\mathrm{step}}$. Without the fast-forwarding oracle, $T_{\mathrm{FF}}$ would grow linearly with $n$ and $T_{\mathrm{total}}$ would acquire an additional factor of $n_t$. Eq.~\eqref{eq:Tstep} makes the dependence on the entanglement budget explicit. For $d_{\max}=\mathcal{O}(1)$ and $M=\mathrm{poly}(q)$,
$T_{\mathrm{step}}=\mathrm{polylog}(N)$ under the assumption of a
preconditioner achieving $\kappa_{\mathrm{eff}}=\mathrm{polylog}(N)$
(see above), and provided $\|u^{n+1}\|$ is not exponentially small.
Without preconditioning, $\kappa=\Theta(N^{2})$ and the HHL contribution
scales as $\widetilde{\mathcal{O}}(N^{2})$. For $d_{\max}=\mathcal{O}(\log q)$ with $M=q^{\mathcal{O}(\log q)}$, $T_{\mathrm{step}}=\exp\!\big(\mathcal{O}(\log^{2}\log N)\big)$, a quasi-exponential speedup over classical methods whose cost scales as $\mathrm{poly}(N)$. This expression summarizes the end-to-end cost of the scheme developed in this paper: an MPS-compressed encoding of the fluid state feeding a Burgers'-validated nonlinear evolution primitive, coupled to an HHL pressure solve and an FPAA-stabilized LCU arithmetic circuit, together realizing a fully coherent quantum solver for the incompressible Navier-Stokes equations.

% 1. Choose the style of your citations (plain, ieeetr, unsrt, alpha, etc.)
\bibliographystyle{unsrt} 

% 2. Tell LaTeX the name of your .bib file (without the .bib extension)
\bibliography{references}

@article{shende2006synthesis,
  title={Synthesis of quantum-logic circuits},
  author={Shende, Vivek V and Bullock, Stephen S and Markov, Igor L},
  journal={IEEE Transactions on Computer-Aided Design of Integrated Circuits and Systems},
  volume={25},
  number={6},
  pages={1000--1010},
  year={2006},
  publisher={IEEE}
}

@book{nielsen2010quantum,
  title={Quantum computation and quantum information},
  author={Nielsen, Michael A and Chuang, Isaac L},
  year={2010},
  publisher={Cambridge university press}
}

@misc{shao2018linear,
  title={From linear combination of quantum states to Grover's searching algorithm},
  author={Changpeng Shao},
  year={2018},
  eprint={1807.09693},
  archivePrefix={arXiv},
  primaryClass={quant-ph},
  url={https://doi.org/10.48550/arXiv.1807.09693}
}

@article{yoder2014fixed,
  title={Fixed-point quantum search with an optimal number of queries},
  author={Yoder, Theodore J and Low, George H and Chuang, Isaac L},
  journal={Physical Review Letters},
  volume={113},
  number={21},
  pages={210501},
  year={2014},
  publisher={APS},
  doi={10.1103/PhysRevLett.113.210501},
  url={https://doi.org/10.1103/PhysRevLett.113.210501}
}

@misc{jesus2026time,
  title={Time evolution of nonlinear dynamics on a quantum processor},
  author={Jos{\'{e}} Diogo da Costa Jesus and Abhishek Setty and Tommaso Calarco and Dieter Jaksch and F. A. C{\'{a}}rdenas-L{\'{o}}pez and Felix Motzoi},
  year={2026},
  eprint={2608.13041},
  archivePrefix={arXiv},
  primaryClass={quant-ph}
}

@misc{siegl2026efficient,
  title={Efficient Treatment of Non-Linearity in Quantum Computational Fluid Dynamics Using Hybrid Tensor Networks},
  author={Pia Siegl and Nis-Luca van H{\"{u}}lst and Maximilian Mandelt Buxad{\'{e}} and Tomohiro Hashizume and Dieter Jaksch},
  year={2026},
  eprint={2608.24150},
  archivePrefix={arXiv},
  primaryClass={quant-ph}
}

@article{harrow2009quantum,
  title={Quantum algorithm for linear systems of equations},
  author={Harrow, Aram W and Hassidim, Avinatan and Lloyd, Seth},
  journal={Physical Review Letters},
  volume={103},
  number={15},
  pages={150502},
  year={2009},
  publisher={APS}
}

@misc{gonzalezconde2024quantum,
  title={Quantum Carleman linearisation efficiency in nonlinear fluid dynamics}, 
  author={Gonzalez-Conde, J. and Lewis, D. and Bharadwaj, S. S. and Sanz, M.},
  year={2024},
  eprint={2410.23057},
  archivePrefix={arXiv},
  primaryClass={quant-ph},
  url={https://doi.org/10.48550/arxiv.2410.23057}
}

@article{holscher2024quantum,
  title={Quantum-Inspired Fluid Simulation of 2D Turbulence with GPU Acceleration},
  author={H{\"o}lscher, L. and Rao, P. and M{\"u}ller, L. and Klepsch, J. and Luckow, A. and Stollenwerk, T. and Wilhelm, F. K.},
  journal={Physical Review Research},
  volume={7},
  pages={013112},
  year={2024},
  doi={10.1103/PhysRevResearch.7.013112},
  url={https://doi.org/10.1103/PhysRevResearch.7.013112}
}

@misc{itani2021analysis,
  title={Analysis of Carlemann Linearization of Lattice Boltzmann}, 
  author={Itani, W. and Succi, S.},
  year={2021},
  eprint={2111.11327},
  archivePrefix={arXiv},
  primaryClass={physics.comp-ph},
  url={https://doi.org/10.48550/arxiv.2111.11327}
}

@article{leong2022variational,
  title={Variational quantum evolution equation solver},
  author={Leong, F. Y. and Ewe, W.-B. and Koh, D. E.},
  journal={Scientific Reports},
  volume={12},
  year={2022},
  doi={10.1038/s41598-022-14906-3},
  url={https://doi.org/10.1038/s41598-022-14906-3}
}

@article{Cirstoiu2020VFF,
  author    = {C{\^{\i}}rstoiu, Cristina and Holmes, Zo{\"e} and Iosue, Joseph and Cincio, Lukasz and Coles, Patrick J. and Sornborger, Andrew},
  title     = {Variational fast forwarding for quantum simulation beyond the coherence time},
  journal   = {npj Quantum Information},
  volume    = {6},
  number    = {1},
  pages     = {82},
  year      = {2020},
  doi       = {10.1038/s41534-020-00302-0},
  eprint    = {1910.04292},
  archivePrefix = {arXiv}
}

@article{Cramer2010MPSTomography,
  author    = {Cramer, Marcus and Plenio, Martin B. and Flammia, Steven T. and Somma, Rolando and Gross, David and Bartlett, Stephen D. and Landon-Cardinal, Olivier and Poulin, David and Liu, Yi-Kai},
  title     = {Efficient quantum state tomography},
  journal   = {Nature Communications},
  volume    = {1},
  number    = {1},
  pages     = {149},
  year      = {2010},
  doi       = {10.1038/ncomms1147},
  eprint    = {1101.4366},
  archivePrefix = {arXiv}
}

@article{schon2005sequential,
  author        = {Sch{\"o}n, C. and Solano, E. and Verstraete, F. and Cirac, J. I. and Wolf, M. M.},
  title         = {Sequential Generation of Entangled Multiqubit States},
  journal       = {Physical Review Letters},
  volume        = {95},
  number        = {11},
  pages         = {110503},
  year          = {2005},
  doi           = {10.1103/PhysRevLett.95.110503},
  eprint        = {quant-ph/0501096},
  archivePrefix = {arXiv}
}

@article{schon2007sequential,
  author        = {Sch{\"o}n, C. and Hammerer, K. and Wolf, M. M. and Cirac, J. I. and Solano, E.},
  title         = {Sequential Generation of Matrix-Product States in Cavity {QED}},
  journal       = {Physical Review A},
  volume        = {75},
  number        = {3},
  pages         = {032311},
  year          = {2007},
  doi           = {10.1103/PhysRevA.75.032311},
  eprint        = {quant-ph/0612101},
  archivePrefix = {arXiv}
}

@inproceedings{GopalakrishnanMeena2026TensorNetworkBurgers,
  author    = {Gopalakrishnan Meena, Muralikrishnan and Jones, Vincent and Zhang, Yu and Gao, Xinfeng},
  title     = {A Tensor Network-based Quantum Algorithm for the Nonlinear {1D} {Burgers'} Equation},
  booktitle = {AIAA SCITECH 2026 Forum},
  year      = {2026},
  month     = jan,
  pages     = {1--16},
  address   = {Orlando, FL},
  publisher = {American Institute of Aeronautics and Astronautics},
  doi       = {10.2514/6.2026-1932},
  url       = {https://doi.org/10.2514/6.2026-1932}
}

@article{chorin68,
  title={Numerical solution of the Navier-Stokes equations},
  author={Chorin, Alexandre Joel},
  journal={Mathematics of Computation},
  volume={22},
  number={104},
  pages={745--762},
  year={1968}
}

@book{anderson95,
  title={Computational Fluid Dynamics},
  author={Anderson, John D.},
  year={1995},
  publisher={McGraw-Hill}
}

\end{document}